\documentclass[10pt,aps,prc,floatfix,twocolumn,nofootinbib, superscriptaddress,preprintnumbers]{revtex4-1}

\usepackage{amsfonts,amsmath,amssymb,bm, xspace}
\usepackage{color,graphicx}
\usepackage{bbm}
\usepackage{dcolumn}                 
\graphicspath{{./figures/}}
\usepackage{graphicx}
\usepackage{float}
\usepackage[dvipsnames]{xcolor}
\usepackage{bbold}
\usepackage{enumitem}
\usepackage[normalem]{ulem}
\usepackage[colorlinks=true,
linkcolor=blue,anchorcolor=blue,citecolor=blue,
hypertexnames=false]{hyperref}       
\usepackage{float}
\usepackage{array,physics}
\usepackage[normalem]{ulem}
\usepackage{tikz}
\newcolumntype{d}[1]{D{.}{.}{#1}}

\hypersetup{%
    pdfsubject=Paper,
    pdfkeywords={nuclear physics} 
    unicode=true,
    breaklinks=true,
     colorlinks   = true,
     linkcolor = blue,
     citecolor = blue,
     menucolor = blue,
     urlcolor = blue
}

\begin{document}

\title{Gluon condensate evaporation driven by thermal dilaton fluctuations \\ in pure-gauge QCD}

\author{L. Passarella}
\affiliation{Department of Applied Science and Technology, Politecnico di Torino, I-10129, Torino, Italy}
\affiliation{INFN, Sezione di Torino, I-10126, Torino, Italy}

\author{A. Drago}
\affiliation{Department of Physics and Earth Science, University of Ferrara, via Saragat 1, I-44122 Ferrara, Italy}
\affiliation{INFN, Sezione di Ferrara, via Saragat 1, I-44122 Ferrara, Italy}

\author{A. Lavagno}
\affiliation{Department of Applied Science and Technology, Politecnico di Torino, I-10129, Torino, Italy}
\affiliation{INFN, Sezione di Torino, I-10126, Torino, Italy}

\begin{abstract}
We investigate the finite temperature equation of state within an effective theoretical framework in which a dilaton field encodes the breaking of scale invariance in QCD. This work extends a previous study of the pure-gauge $SU(3)_c$ sector, where the dynamics of the gluon condensate was described by an effective dilaton Lagrangian. In this approach, the condensate dominates the thermodynamics below the critical temperature $T_c$, while the contribution of quasi-free gluons grows progressively above the transition. The main focus of the present work is the role of thermal fluctuations of the dilaton field. These fluctuations are included self-consistently and provide the dominant nonperturbative contribution in the deconfined phase. Above $T_c$, they modify the effective dilaton mass and regulate the residual dilaton contribution to the thermodynamic potential, thereby describing the gradual melting of nonperturbative gluonic correlations. We also include the $2^{++}$ and $4^{++}$ states on the leading-even signature glueball trajectory in the confined phase, where they can be interpreted as additional bound-state excitations of the gluon condensate. Their vacuum spectrum is assumed to follow a linear Regge trajectory, with masses controlled by the temperature dependence of the confining string tension. Together, thermal dilaton fluctuations above $T_c$ and the temperature-dependent excited glueball spectrum below $T_c$ reduce the latent heat and improve agreement with lattice results for the trace anomaly near the transition, while preserving its first-order character.

\end{abstract}

\maketitle
\section{Introduction}

One of the key challenges in QCD is understanding the thermodynamics of strongly interacting matter. In this context, the equation of state (EOS) plays a central role, as it encodes the thermodynamic relationships between pressure, energy density and entropy as a function of temperature and baryon chemical potential \cite{Fukushima_2010,Borsanyi:2013bia,Adam:2026rnt}. Furthermore, it provides essential insights for modeling a wide range of phenomena, including relativistic heavy-ion collisions, the evolution of the early universe and the interiors of compact stars \cite{Spieles2020,Boyanovsky_2006,PhysRevLett.128.131301,Formaggio:2025nde,Lattimer_2004,Guerrini:2024gzu,Passarella:2026mxy}.

Lattice QCD simulations have shown that, at physical quark masses and vanishing baryon chemical potential, the transition from confined hadronic matter to the deconfined quark-gluon phase is a smooth crossover \cite{Aoki_2006}. At finite baryon chemical potential, lattice-based analyses constrain the location of a possible QCD critical point \cite{Borsanyi:2025dyp}. Extrapolating contours of constant entropy density obtained from lattice data, Ref. \cite{Shah:2026pue} constructs an equation of state with a critical point. 

Although finite-temperature QCD with dynamical fermions has been extensively investigated in recent years, the pure-gauge sector remains of fundamental interest. It provides a clean theoretical framework in which the gluonic dynamics of deconfinement can be isolated, without the additional complications associated with dynamical quarks. In contrast to full QCD, the pure-gauge theory exhibits a first-order phase transition at a critical temperature $T_c$ \cite{Svetitsky:1982gs,Lucini_2005,Bors_nyi_2012}. This makes it an ideal setting for studying the role of the gluon condensate, scale symmetry breaking, and nonperturbative gluonic correlations in the deconfinement mechanism. The thermodynamics of the pure-gauge theory has been extensively investigated on the lattice, leading to precise determinations of key observables such as the pressure, energy density, entropy density, and trace anomaly \cite{PhysRevD.105.074513,Giusti:2016iqr,Giusti:2025fxu,Panero:2009tv}. An effective gluon quasiparticle description of pure-gauge thermodynamics has also been constructed using lattice entropy data \cite{Guo:2026cmy}.

Several effective Lagrangian approaches have been developed to describe the thermodynamics of strongly interacting matter and the dynamics of the phase transition \cite{Carter:1997fn,Sasaki:2012bi,PhysRevD.91.125034,PhysRevLett.99.242301,PhysRevC.79.045801,Agasian:2017tag,Lukashov:2025pvd}. For the pure-gauge sector, the central ingredient is the quantum breaking of scale invariance, encoded in the trace anomaly. This manifests itself through the non-conservation of the dilatation current and is closely connected with the emergence of the gluon condensate. To incorporate the QCD trace anomaly into effective models, a common approach is to introduce an effective scalar field, known as the dilaton, associated with the gluon condensate \cite{PhysRevD.21.3393,Migdal:1982jp}. The dilaton potential is constructed to reproduce the anomalous breaking of scale invariance, providing a phenomenological description of nonperturbative gluonic dynamics \cite{PhysRevC.61.045206,DRAGO2004165}.

The starting point of this paper is a previous study of pure $SU(3)_c$ gauge theory \cite{DRAGO2004165}, in which a theoretical model based on the evaporation picture was developed: for $T \leq T_c$, the dynamics is dominated by the gluon condensate, whereas for $T > T_c$, gluons evaporate from the condensate and behave as quasi-free particles~\cite{Simonov:1992bc}. In the present investigation, we extend the previous mean-field analysis by incorporating thermal fluctuations of the dilaton field \cite{PhysRevC.61.045206,Mocsy:2004ab,Passarella:2026fpm}. 
This treatment provides a more complete thermodynamic description of the system, particularly near the deconfinement transition. We also consider excited glueball states to describe residual nonperturbative effects in this region. These states are assumed to lie on Regge trajectories \cite{Meyer_2005}, consistent with their interpretation as extended gluonic bound states arising from confining dynamics. Their masses are assumed to decrease as the transition is approached from below, following the reduction in the confining string tension, whose temperature dependence is constrained by lattice results \cite{PhysRevD.85.077501}.

Overall, the combined effect of thermal dilaton fluctuations and excited glueball degrees of freedom smooths the behavior of the trace anomaly and reduces the latent heat of the transition. This feature may be particularly relevant for future extensions of the model to finite baryon density, where the interplay between gluonic and baryonic degrees of freedom could modify the strength and order of the phase transition.
\section{Model description}\label{model_description}

In the absence of quark masses, the classical QCD Lagrangian is scale invariant. Quantum effects break this symmetry through the trace anomaly and generate the characteristic scale of the theory \cite{PhysRevD.21.3393,Migdal:1982jp}. To incorporate the gluonic contribution to the trace anomaly within an effective field framework, a scalar dilaton field is introduced as an effective degree of freedom associated with the gluon condensate \cite{Migdal:1982jp,Ellis:1984jv}. Its potential is constructed to reproduce the anomalous breaking of scale invariance, while its equilibrium expectation value provides a phenomenological measure of the evolution of the gluon condensate. A commonly employed effective dilaton Lagrangian takes the form \cite{PhysRevC.61.045206,DRAGO2004165}
\begin{equation}
 \mathcal{L}_{\mathrm{dil}} = \frac{1}{2}\partial_\mu \phi\partial^{\mu} \phi - \mathcal{V(\phi)} \ , \label{lagra2004}
\end{equation}
where the effective dilaton potential $V(\phi)$ can be written as 
\begin{eqnarray}
\mathcal{V}(\phi) &=& \frac{B}{4}\Bigg(-\phi^4+\phi^4\ln{\frac{\phi^4}{\phi_0^4}}\Bigg) \nonumber\\
&\equiv& 
\frac{B_0}{4}\Bigg(-\chi^4+\chi^4\ln{\chi^4}\Bigg)\,, \label{dilapot}
\end{eqnarray}
where $\phi_0$ denotes the vacuum expectation value of the dilaton field, $\chi = \phi/\phi_0$ and $B_0 = B\phi_0^4$. 

At one loop, the connection between the violation of the scale invariance and the gluon condensation phenomenon is
\begin{equation}
    \langle\partial_{\mu}j^{\mu}_{\mathrm{QCD}}\rangle = -\frac{11N_c}{96\pi^2}\langle(gG)^2\rangle,
\end{equation}
where $j^{\mu}_{\mathrm{QCD}}$ is the dilatation current and $G^2$ the gluon field strength. The violation of the scale invariance must satisfy the following equality
\begin{equation}
    \langle\partial_{\mu}j^{\mu}_{\mathrm{dil}}\rangle =\langle\partial_{\mu}j^{\mu}_{\mathrm{QCD}}\rangle,
\end{equation}
with
\begin{equation}
    \partial_{\mu}j^{\mu}_{\mathrm{dil}} = 4\mathcal{V}-\frac{\partial \mathcal{V}}{\partial\phi} \phi=-B\phi^4.
\end{equation}
Evaluating this expression at $\phi=\phi_0$ and matching it to the QCD vacuum trace anomaly gives $B_0=\frac{11N_c}{96\pi^2}\langle(gG)^2\rangle_0$, where the subscript denotes the vacuum expectation value.

The scalar glueball mass is determined by small oscillations of the dilaton field around the minimum of the potential $\mathcal{V}(\phi)$ at $\phi=\phi_0$ and is given by $m_{\chi}=2\phi_0\sqrt{B}$. The two parameters of the dilaton potential, $\phi_0$ and $B$, are thus fixed by specifying the vacuum scalar glueball mass and the vacuum gluon condensate, whose values are constrained by lattice calculations (we report the para\-me\-ter values in the next section). 

The above potential explicitly breaks scale invariance and reproduces the structure of the trace anomaly at the effective level. Fluctuations around the vacuum expectation value of $\chi$ can be interpreted as scalar glueball excitations, establishing a direct connection between the dilaton dynamics and the nonperturbative gluonic sector of QCD. The expectation value of the dilaton field decreases as thermal effects progressively melt the gluon condensate, consequently, the dilaton framework provides a natural tool for investigating  the EOS in the vicinity of the critical temperature.

At finite temperature, thermal fluctuations of the dilaton field may become significant, particularly near the deconfinement transition. To describe these effects, we decompose the field into its thermal expectation value and a fluctuating component \cite{PhysRevC.61.045206,Mocsy:2004ab},
\begin{equation}
\chi = \bar{\chi} + \Delta,
\end{equation}
where $\bar{\chi}=\langle\chi\rangle$ denotes the thermal expectation value and $\Delta$ represents the fluctuations, with $\langle\Delta\rangle=0$. These fluctuations contribute to the thermodynamic potential through thermal excitations of the scalar glueball mode associated with the dilaton field. 

The thermal fluctuations are given by \cite{PhysRevC.61.045206,Mocsy:2004ab}
\begin{equation}
    \langle \Delta^2 \rangle = \frac{1}{2 \pi^2 \phi_0^2} \int_0^{\infty} \frac{k^2}{\epsilon_\chi} \frac{1}{e^{\beta \epsilon_\chi}-1} \, dk \ , \label{eq:delta}
\end{equation}
where $\epsilon_\chi^2 = k^2+ m_{\chi}^{*2}$ is the energy of a thermal dilaton excitation. The quantity $m_\chi^*$ denotes the effective in-medium dilaton mass, which is obtained from the curvature of the thermally averaged effective potential, 
\begin{equation}
    \phi_0^2m_{\chi}^{*2} = -\Big\langle\frac{\partial^2\mathcal{L}_{\mathrm{dil}}}{\partial\Delta^2}\Big\rangle = 6B_0\langle\chi^2 \ln\chi^2\rangle+4B_0(\bar{\chi}^2+\langle\Delta^2\rangle).\label{eq:mass_dill}
\end{equation}

The inclusion of thermal fluctuations leads to a nontrivial feedback mechanism between the fluctuation strength and the effective mass. Indeed, the effective mass $m_\chi^*$ enters the Bose-Einstein distribution appearing in Eq.~(\ref{eq:delta}), thereby determining the magnitude of the fluctuations. At the same time, the fluctuation term $\langle\Delta^2\rangle$ contributes directly to the effective mass through Eq.~(\ref{eq:mass_dill}). As a consequence, Eqs.~(\ref{eq:delta}) and (\ref{eq:mass_dill}) constitute a coupled set of nonlinear equations that must be solved self-consistently for each value of the dilaton mean field and temperature.

Since the dilaton potential contains nonlinear functions of
\(\chi\), the thermal average of a generic quantity \(f(\chi)\) must be
performed over the distribution of fluctuations rather than evaluated at
\(\bar{\chi}\) alone. In the Gaussian approximation, this distribution is
given by \cite{PhysRevC.61.045206,Mocsy:2004ab}
\begin{equation}
    P_{\chi}(z)
    =
    \frac{1}{\sqrt{2\pi \langle \Delta^2\rangle}}
    \exp\left[
    -\frac{z^{2}}
    {2\langle \Delta^2\rangle}
    \right]\, ,
\end{equation}
and hence
\begin{equation}
    \bigl\langle f(\chi)\bigr\rangle
    =
    \int_{-\infty}^{\infty}
    dz\,
    P_{\chi}(z)\, 
    f(\bar{\chi}+z)\,.
    \label{fluc_form}
\end{equation}
This prescription amounts to averaging the nonlinear dilaton dynamics over all thermal configurations of the fluctuating field around its mean value. 

In the following, we construct the thermodynamic potential by combining the dilaton contribution with a thermal gluon component described through a phenomenological evaporation mechanism. This framework describes the evolution from a low-temperature phase dominated by the condensate to a high-temperature regime dominated by quasi-free gluons.

The thermodynamic potential density is therefore given by
\begin{align}
\Omega_0(\chi, T)= \Omega_{\rm dil}(\chi, T)-P_{\rm glu}(\chi, T)-P_{\rm{int}}
(\chi, T)  
\, , \label{eq:potTOT}
\end{align}
where the dilaton contribution reads 
\begin{equation}
 \Omega_{\rm dil}(\chi, T)=\langle \mathcal{V}(\chi)\rangle+\frac{B_0}{4}
-\frac{1}{2}\phi_0^2 m_{\chi}^{*2}\big<\Delta^2\big>-P_{\rm dil}^{\rm th}
\, .\label{eq:omega_dil}
\end{equation}
Here, $\mathcal V(\chi)$ is the dilaton potential of Eq.~(\ref{dilapot}). The additive term $B_0/4=-\mathcal V(\phi_0)$ ensures that the thermodynamic potential vanishes in the vacuum. The quadratic fluctuation term is subtracted to avoid double counting.
 
The thermal pressure of dilaton excitations is given by
\begin{equation}
       P_{\rm{dil}}^{\rm th}(\chi, T) =  - T\int \frac{d^3k}{(2\pi)^3} \ln{\Big(1 - e^{-\beta \sqrt{k^2 + m_{\chi}^{*2}}}\Big)} \, .\label{eq:pdil}
\end{equation}
The full contribution of the dilaton sector to the pressure is therefore $P_{\rm dil}=-\Omega_{\rm dil}$.

The self-consistent inclusion of thermal dilaton fluctuations in the determination of $m_\chi^*$ keeps the squared effective mass nonnegative at small values of the mean field in the temperature range considered,
so that the thermodynamic potential remains real and no prescription based on minimizing only its real part is required, as adopted in Ref.~\cite{DRAGO2004165}.

In Eq. (\ref{eq:potTOT}), $P_{\rm{glu}}$ is due to the quasi-free gluons which encodes the temperature-dependent gluonic pressure generated by the evaporation of the condensate by means of an infrared cut-off $K(\chi)$ (see below for details) in the gluon distribution function,  
\begin{align}
    P_{\rm{glu}}(\chi, T) = & 
   -2 (N_c^2 - 1) T 
   \int \frac{d^3k}{(2\pi)^3} 
   \ln \left( 1 - e^{-k/T} \right) \notag \\
   &\times \Theta \left( k - K(\chi) \right) \,. \label{eq:pqfree}
\end{align}

Finally, lattice data indicate that the Stefan--Boltzmann limit is not reached even at temperatures several times larger than $T_c$, since pressure, energy density, and entropy remain below their ideal-gas values. Perturbative corrections to the gluonic pressure are therefore required above $T_c$. As our focus is the critical region, as in Ref.~\cite{DRAGO2004165}, we include only the leading \(\mathcal{O}(g^2)\) correction, whose contribution to the pressure reads 
\begin{align}
      &P_{\rm{int}}(\chi, T) = g^2 N_c (N_c^2 - 1) \Bigg\{ (-3) \Bigg[
      \int \frac{d^3k}{(2\pi)^3} \frac{1}{k} N_B \left( \frac{k}{T} \right) \notag\\  
      & \times\Theta ( k - K(\chi) ) 
      \Bigg]^2  + \int \frac{d^3k_1}{(2\pi)^3} \frac{d^3k_2}{(2\pi)^3} 
      \frac{1}{k_1 k_2} N_B \left( \frac{k_1}{T} \right) \notag\\
      & N_B \left( \frac{k_2}{T} \right) 
      \Theta \left( k_1 - K(\chi) \right)   \Theta \left( k_2 -  K(\chi) \right) \times \notag \\ 
      &   \Bigg[  \frac{9}{4} \Theta \bigg( |\boldsymbol{k}_1 + \boldsymbol{k}_2| - K(\chi) \bigg) 
         - \frac{1}{4} \Theta \left( |\boldsymbol{k}_1 - \boldsymbol{k}_2| - K(\chi) \right) 
      \Bigg]
      \Bigg\} \ , \label{eq:p_int}
   \end{align}
where $N_B(x)=(e^x-1)^{-1}$ is the Bose–Einstein distribution and
$g^2$ is the temperature dependent running coupling-constant
\begin{equation}
g^2(T)=\frac{48\pi^2}{11N_c\ln\left[(T^2+S^2)/\Lambda^2\right]},
\label{g2}
\end{equation}
where $S$ is an infrared regulator of the running coupling \cite{DRAGO2004165}. The scale $\Lambda$ entering the coupling is identified with the critical temperature $T_c$.

At high temperatures, thermodynamic observables are expected to be dominated by quasi-free gluons rather than by glueball excitations of the dilaton field. Conversely, below the critical temperature $T_c$, where the dilaton field exhibits a discontinuous drop, quasi-free gluonic degrees of freedom should be strongly suppressed. In our model gluons are frozen inside the gluon condensate for $T<T_c$, while above $T_c$ the condensate evaporates and releases quasi-free gluons.
This evaporation mechanism is implemented by introducing an infrared cutoff $K(\chi)$ in the gluon distribution function appearing in Eq.s~(\ref{eq:pqfree}) and (\ref{eq:p_int}). As a result, only gluons with momenta larger than $K$ contribute to the thermodynamics of the system. 

In the present treatment, we adopt a parametrization of the infrared cutoff that differs from that used in Ref.~\cite{DRAGO2004165}, namely 
\begin{equation}
K(\chi)=\frac{A}{1-F(T)\langle\chi^2\rangle}
\equiv\frac{A}{1-F(T)[\bar{\chi}^2+\langle\Delta^2\rangle]}\,,
\label{cutoffIR}
\end{equation}
where $A$ is a phenomenological parameter of order $1$ GeV that sets the energy scale of the infrared cutoff, below which quasi-free gluonic modes are excluded from the thermal contribution. 
For each $T$ and $\bar\chi$, we solve the Gaussian gap equations (\ref{eq:delta}) and (\ref{eq:mass_dill}) within the dilaton sector and use the resulting fluctuation variance $\langle\Delta^2\rangle$ in the phenomenological gluonic cutoff of Eq. (\ref{cutoffIR}). The form factor is chosen as
\begin{equation}
F(T)=
\begin{cases}
1, & T\leq T_c \,,\\[2mm]
\displaystyle\left[1+\lambda\left(\frac{T}{T_c}-1\right)^{3/2}\right]^{-1}\,,
& T>T_c\,,
\end{cases}
\label{formfactor}
\end{equation}
where $\lambda$ sets the temperature scale over which residual gluonic correlations influence the cutoff above the transition.

As discussed in detail in the next section, below $T_c$ thermal dilaton fluctuations are exponentially suppressed and the condensate remains close to its vacuum value. Consequently, $\langle\chi^2\rangle\simeq1$ and the infrared cutoff becomes very large, strongly suppressing quasi-free gluonic contributions to the thermodynamic potential. At $T_c$, the dilaton mean field $\bar\chi$ drops discontinuously to zero, while above the transition $\langle\Delta^2\rangle$ increases with temperature. The form factor $F(T)$ phenomenologically regulates the influence of these fluctuations on the cutoff, parametrizing the persistence of residual nonperturbative gluonic correlations above $T_c$. Its decreasing behavior progressively attenuates their contribution to the cutoff. At high temperatures, $F(T)\langle\Delta^2\rangle$ becomes negligible and the cutoff approaches its minimum value $A$, allowing quasi-free gluonic modes to populate the thermal bath.

In addition to the $0^{++}$ dilaton mode, we consider the $2^{++}$ and $4^{++}$ glueballs below $T_c$ to account for nonperturbative gluonic correlations and improve agreement with lattice thermodynamics near deconfinement. These states lie on the leading even-signature Regge trajectory~\cite{Meyer_2005}, whose intercept and slope resemble those of the pomeron, whereas the scalar state is assigned to a daughter trajectory. Following Ref. \cite{Meyer_2005}, the vacuum masses on the leading glueball Regge trajectory are parametrized as
\begin{equation}
M_J^2(0)=\frac{2\pi\sigma_0}{\alpha'}(J-\alpha_0)\,,
\label{mjvac}
\end{equation}
where $\sigma_0$ is the zero-temperature string tension, and $\alpha_0$ and $\alpha'$ 
are the intercept and dimensionless slope, respectively. 

We adopt the conventional value $\sqrt{\sigma_0}=0.42$~GeV for the string tension and take $M(2^{++})=2.376$~GeV and $M(4^{++})=3.690$~GeV as spectroscopic inputs~\cite{Trotti_2023}. These two masses determine the parameters of the leading trajectory, yielding $\alpha_0\simeq 0.583$ and $\alpha'\simeq 0.278$.

This choice defines a minimal phenomenological extension of the scalar dilaton sector. Higher-spin members of the leading trajectory, other \(J^{PC}\) channels and radial excitations are not included. More comprehensive glueball resonance-gas studies consider broader lattice spectra supplemented by additional Regge excitations~\cite{Trotti_2023}. Here we focus on the thermodynamic effect of temperature-dependent string-tension scaling in the selected channels; the quantitative impact of the omitted states remains to be assessed.

In the confined phase, we model thermal modifications of the excited glueball spectrum through a temperature-dependent string tension $\sigma(T)$. At zero temperature, the string tension determines the linear rise of the static quark-antiquark potential at large distances; at finite temperature, $\sigma(T)$ is extracted from the corresponding linear term in the static quark-antiquark free energy. Its decrease as $T$ approaches $T_c$ from below is constrained by lattice results \cite{PhysRevD.85.077501}. 
Keeping the intercept and the dimensionless Regge slope fixed at their vacuum values, we adopt the scaling
\begin{equation}
M_J^2(T)=\frac{2\pi\,\sigma(T)}{\alpha'}(J-\alpha_0)
= M_J^2(0)\,\frac{\sigma(T)}{\sigma_0}\,.
\label{mjt}
\end{equation}
For the temperature dependence of $\sigma(T)/\sigma_0$, we use the quenched $SU(3)$ lattice values tabulated as a function of $T/T_c$ in Table I of Ref.~\cite{PhysRevD.85.077501}. 
In this context, analogous string-tension scaling prescriptions for
glueball masses at finite temperature have been considered in
Refs.~\cite{Agasian:2017tag,Caselle:2013qpa}.

The $2^{++}$ and $4^{++}$ glueballs are included only in the confined phase and are treated as noninteracting species. Their pressure contributions are given by
\begin{equation}
    P_{J} = -(2J + 1)\, T \int  \frac{d^3k}{(2\pi)^3}\,\,\ln \left( 1 - e^{-\epsilon_{_{M}}/T} \right)  \, ,
    \label{eq:pressure_excited_glueballs}
\end{equation}
where $\epsilon_{_{M}}=\sqrt{k^2 + M_J^2(T)}$. 

Finally, the excited glueball states are included by adding their contributions to the thermodynamic potential density
\begin{equation}
    \Omega(\chi,T)= \Omega_0 - \sum_{J \in \{2, 4\}} P_{J} \, .
    \label{eq:total_potential_modified}
\end{equation}

Thermodynamic consistency requires that, at each temperature, the physical value of the dilaton mean field \(\bar{\chi}\) is determined by the stationarity condition of the thermodynamic potential density,
\begin{equation}
    \left.
    \frac{\partial\Omega(T,\bar{\chi})}{\partial \bar{\chi}}
    \right|_{T}
    =0 \, ,
\end{equation}
with the stable solution corresponding to a minimum of $\Omega$. Once the equilibrium configuration is obtained, the pressure is given by $P(T)=-\Omega(T,\bar{\chi}_{\rm eq})$ where $\bar{\chi}_{\rm eq}$ denotes the temperature-dependent solution of the gap equation.

The remaining thermodynamic quantities are then obtained from standard thermodynamic relations. In particular, the energy density is given by
\begin{equation}
    \varepsilon(T)= T\frac{dP}{dT}-P \equiv T\,s-P \,,
    \label{eq:en_dens}
\end{equation}
where $s$ is the entropy density and the interaction measure, or trace anomaly, is defined as
\begin{equation}
I(T)=\frac{\varepsilon-3P}{T^4}\equiv T\frac{d}{dT}\left(\frac{P}{T^4}\right) \, ,
\label{trace}
\end{equation}
at vanishing chemical potential. 
This quantity measures the deviation from conformal behavior and is therefore particularly sensitive to the breaking of scale invariance encoded in the dilaton effective potential.
\section{Results}

Before presenting the numerical results, we briefly summarize the model assumptions and parameter choices. As discussed in the previous section, the dilaton potential $\mathcal{V}(\chi)$ in Eq.~(\ref{dilapot}) depends on two parameters $\phi_0$ and $B_0$, which are fixed by the vacuum scalar glueball mass and the vacuum gluon condensate. We follow the vacuum matching procedure of Ref.~\cite{DRAGO2004165} and adopt $m_\chi=1.72$ GeV and $\langle(gG)^2\rangle=0.24$ GeV$^4$ as inputs for the present calculation. 

A crucial ingredient of our formulation is the infrared cutoff in Eq.~(\ref{cutoffIR}), which depends on the form factor in Eq.~(\ref{formfactor}). We set $A=1.17$ GeV and $\lambda=12.3$. The running coupling $g^2(T)$ in Eq.~(\ref{g2}) depends on the infrared regulator $S=7$ GeV and the scale $\Lambda$. The latter is set equal to the critical temperature $T_c$ calculated within the model and is therefore not an independent parameter.

The vacuum masses of the $2^{++}$ and $4^{++}$ glueballs, specified in Sec. II, are taken from Ref. \cite{Trotti_2023}. These masses fix the intercept $\alpha_0$ and the dimensionless slope $\alpha'$ of the Regge trajectory in Eq.~(\ref{mjvac}). The temperature dependence of $\sigma(T)/\sigma_0$ is taken from Ref.~\cite{PhysRevD.85.077501}. These are fixed inputs and introduce no additional adjustable parameters. As discussed below, the high-temperature suppression of the relative dilaton contribution follows here from self-consistent thermal fluctuations, without requiring the additional phenomenological ultraviolet-cutoff prescription adopted in Ref.~\cite{DRAGO2004165}.

\begin{figure}[htb]
    \includegraphics[width=1\linewidth]
    {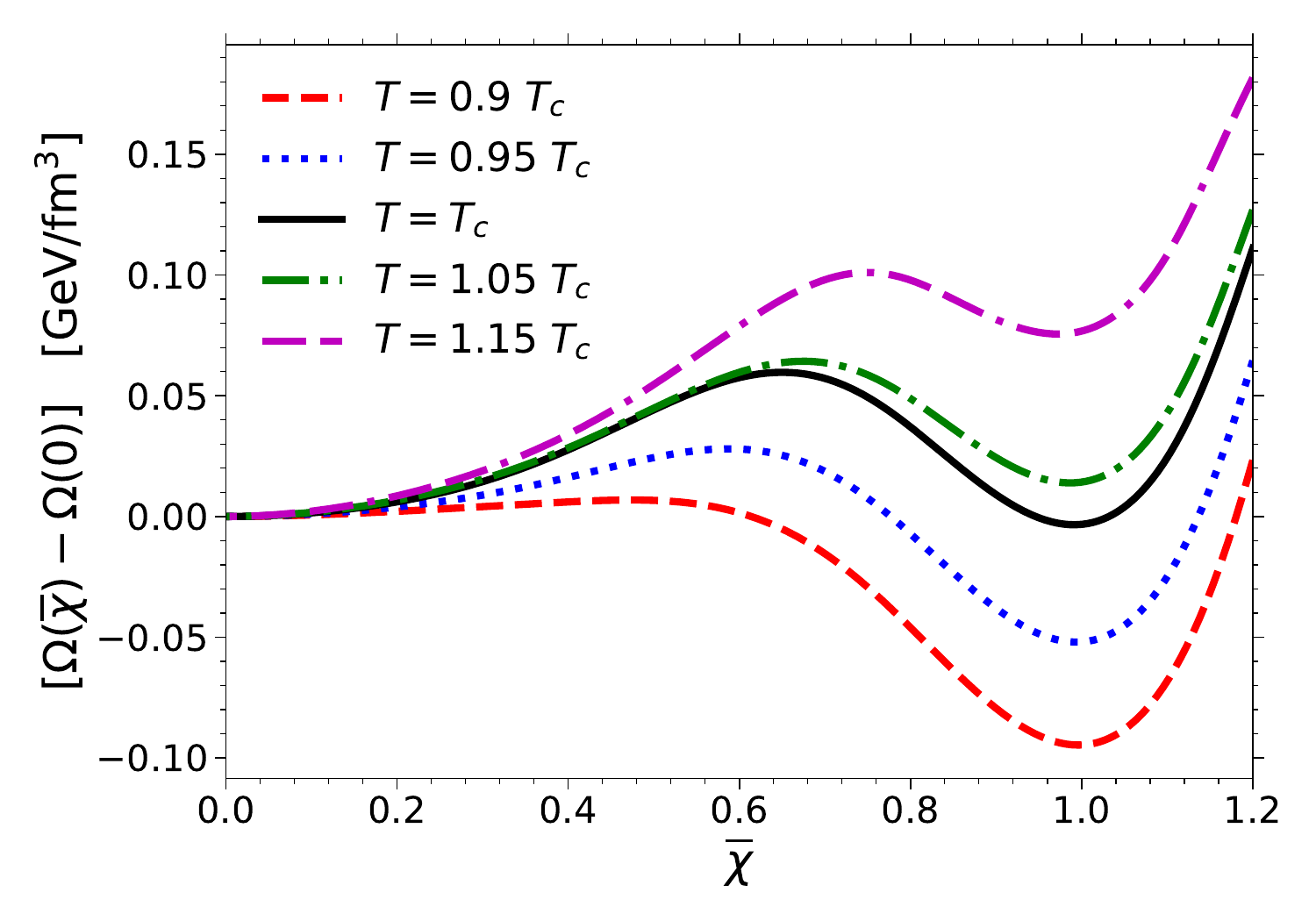}
    \caption{The grand potential density,  $[\Omega(\bar{\chi},T)-\Omega(\bar{\chi}=0,T)]$, is shown as a function of the mean dilaton field $\bar{\chi}$ at different temperatures around $T_c$.\\}
    \label{fig:potVSchi}
\end{figure}

For a given temperature, the total thermodynamic potential density $\Omega(\chi, T)$, defined in Eq.~(\ref{eq:total_potential_modified}), can be eva\-luated as a function of the mean dilaton field $\bar{\chi}$. In Fig.~\ref{fig:potVSchi}, we show its behavior for several temperatures, with the potential shifted by subtracting its value at $\bar\chi=0$.

\begin{figure}[htb]
    \centering
    \includegraphics[width=1.0\linewidth]
    {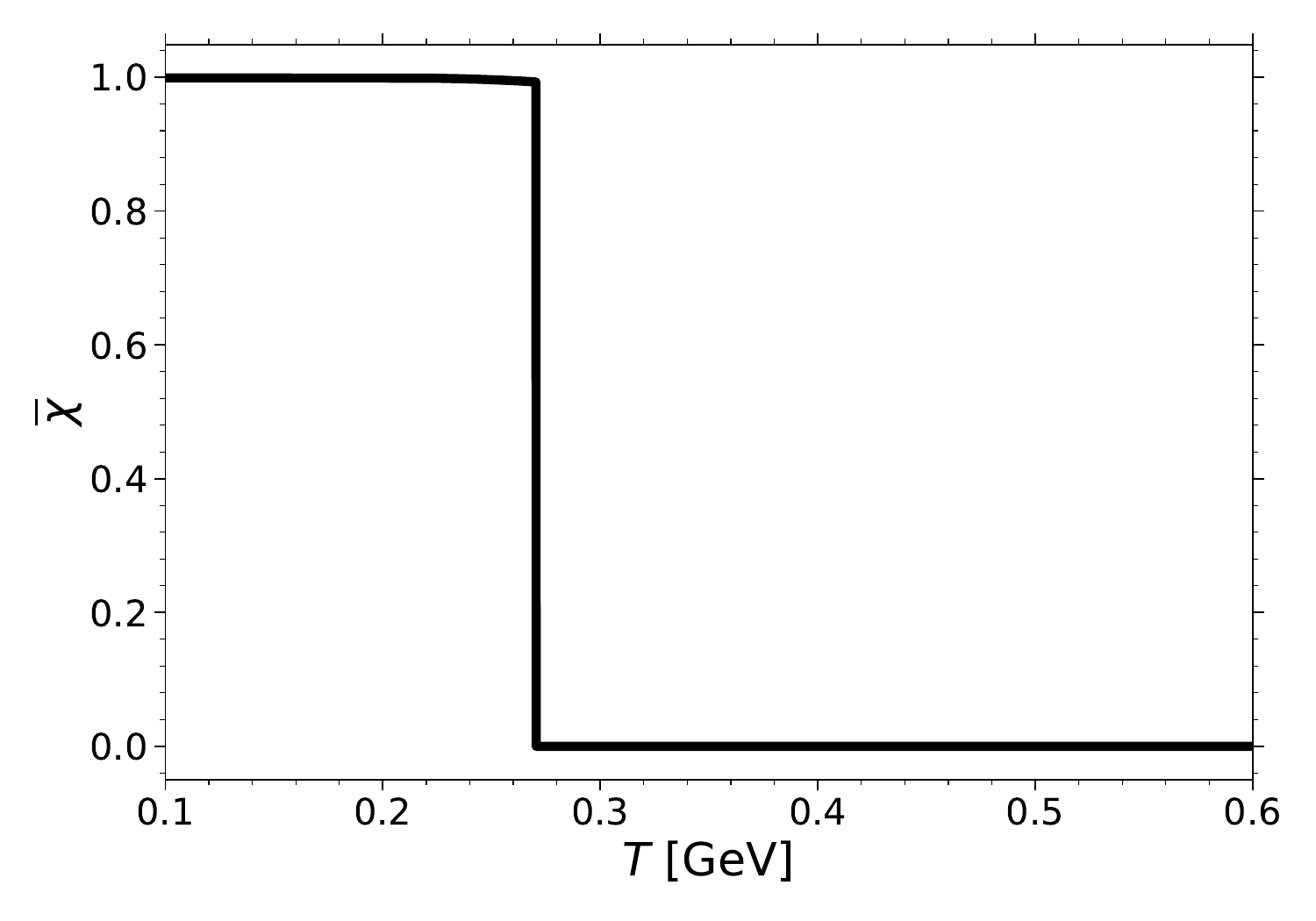}
    \caption{The mean dilaton field, $\bar{\chi}$, as a function of the temperature.}
    \label{fig:chi_plots}
\end{figure}

At the subcritical temperatures shown in Fig.~\ref{fig:potVSchi}, the thermodynamic potential exhibits a local minimum at $\bar\chi=0$ and a global minimum near $\bar\chi=1$. As the temperature increases, the difference between the potential values at the two minima decreases until they become degenerate at $T=T_c$. For $T>T_c$, the minimum at $\bar{\chi}=0$ becomes the global one. The equilibrium dilaton mean field $\bar\chi$ therefore drops discontinuously to zero at the transition, as shown in Fig.~\ref{fig:chi_plots}. This behavior signals the melting of the dilaton condensate and is characteristic of a first-order phase transition. 

The critical temperature $T_c$ is not imposed as an independent external input, but is determined self-consistently as the temperature at which the two competing minima of the thermodynamic potential become degenerate. Its value depends on the model parameters, which are calibrated here to yield $T_c=0.270$ GeV, consistent with lattice estimates for pure $SU(3)$ gauge theory~\cite{Bors_nyi_2012,Lucini:2003zr,Caselle:2018kap}.

It is worth emphasizing that the thermodynamic potential remains real in the present approach. This is a first improvement with respect to the pure mean-field treatment of Ref.~\cite{DRAGO2004165}, where negative squared dilaton mass appears for small values of the field, generating an imaginary contribution to $\Omega(\chi,T)$. The imaginary part was then interpreted as a signal of instability and discarded, while the thermodynamics was obtained by minimizing only the real part of the potential. In our case, the self-consistent inclusion of thermal fluctuations prevents the appearance of negative squared dilaton masses in the relevant field region and the equilibrium thermodynamics can be determined from a real effective thermodynamic potential.

\begin{figure}[htb]
    \centering
    \includegraphics[width=1.0\linewidth]
    {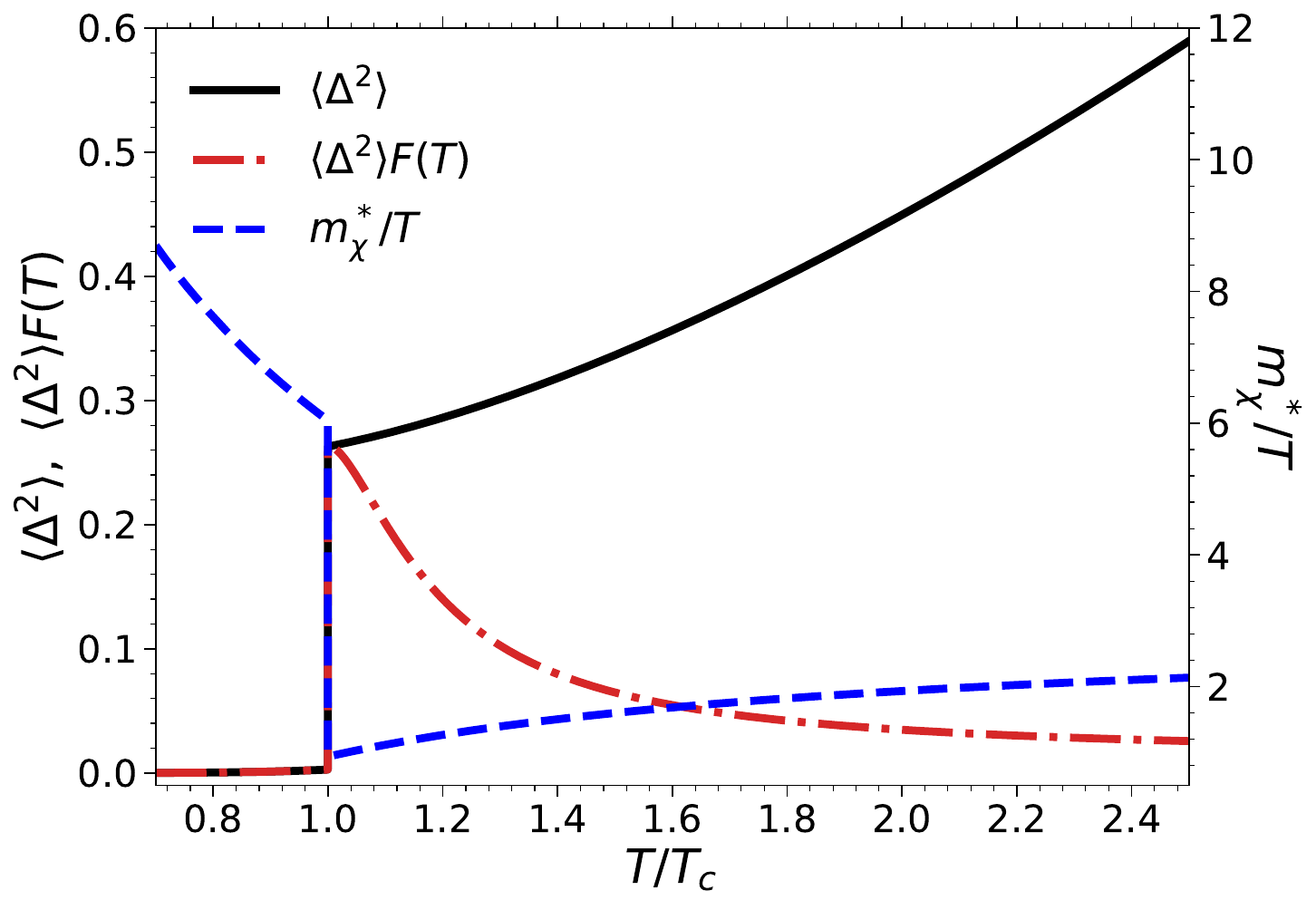}
    \caption{Thermal fluctuations of the dilaton field $\langle \Delta^2\rangle$ (solid balck curve, left axis) as a function of the reduced temperature $T/T_c$. The dash-dotted red curve (left axis) shows the product $F(T)\,\langle\Delta^2\rangle$, where $F(T)$ is the form factor defined in Eq.~\eqref{formfactor}. The dashed blue curve (right axis) shows the ratio $m_\chi^*/T$, where $m_\chi^*$ is the effective dilaton mass defined in Eq.~\eqref{eq:mass_dill} and determined self-consistently from the gap equations.}
    \label{fig:delta_plot}
\end{figure}

The black curve in Fig.~\ref{fig:delta_plot} shows the thermal fluctuation  $\langle\Delta^2\rangle$, obtained by self-consistently solving Eqs.~(\ref{eq:delta}) and (\ref{eq:mass_dill}) at each temperature. In the confined phase, these fluctuations remain strongly suppressed, consistent with a thermodynamic regime dominated by the gluon condensate. At $T_c$, $\langle\Delta^2\rangle$ displays a discontinuous jump, reflecting the first-order nature of the deconfinement transition. 
Above $T_c$, both the variance of the thermal dilaton fluctuations and
the self-consistently determined effective dilaton mass $m_\chi^*$
increase with temperature. Fig.~\ref{fig:delta_plot} shows the ratio
$m_\chi^*/T$ (dashed blue curve, right axis). Below $T_c$, this ratio
decreases with temperature because $m_\chi^*$ remains close to its
vacuum value. It drops discontinuously at $T_c$ and then rises slowly.
This rise suppresses the normalized thermal pressure
$P_{\rm dil}^{\rm th}/T^4$ of the scalar dilaton excitations through the
mass dependence of the pressure integral in Eq.~\eqref{eq:pdil}, without
the need for an additional ultraviolet cutoff. 
This differs from the mean-field formulation of Ref.~\cite{DRAGO2004165}, where a phenomenological ultraviolet cutoff was introduced to suppress the scalar contribution at high temperature.

The gluonic infrared cutoff also differs from that earlier prescription: it depends on the dilaton condensate and its thermal fluctuations, through $\langle\chi^2\rangle=\bar{\chi}^2+\langle\Delta^2\rangle$, rather than on the mean field alone. Consequently, it retains a temperature dependence generated by the fluctuations even above $T_c$, where $\bar{\chi}=0$. However, the continuing growth of the variance should not translate into an indefinitely increasing influence of scalar correlations on the thermodynamic contribution of quasi-free gluons. The phenomenological form factor $F(T)$, introduced in Eq.~(\ref{formfactor}), modulates this fluctuation-dependent contribution to the cutoff, accounting for the progressive attenuation of residual nonperturbative gluonic correlations.

The red curve of Fig.~\ref{fig:delta_plot} shows the temperature dependence of the effective combination $\langle\Delta^2\rangle F(T)$. This quantity decreases at higher temperatures over the range studied, while remaining appreciable near the transition. The cutoff thus approaches $A$, allowing quasi-free gluons to increasingly dominate the thermodynamics. The form factor therefore regulates the influence of the fluctuations on the gluonic cutoff, whereas the suppression of the scalar contribution follows from the self-consistent mass dynamics.

Conceptually related approaches in full QCD include Mott-type descriptions with temperature-dependent phase shifts and resonance widths \cite{Blaschke:2016sqn}, and hybrid EOS based on excluded-volume hadron-resonance gas models matched to partonic degrees of freedom through switching functions \cite{Albright:2014gva}. Finite-temperature glueball mass scales have also been investigated on the lattice in the three-dimensional gauge Ising model \cite{Caselle:2013qpa}.


\begin{figure}[htb]
    \centering
    \includegraphics[width=1\linewidth]{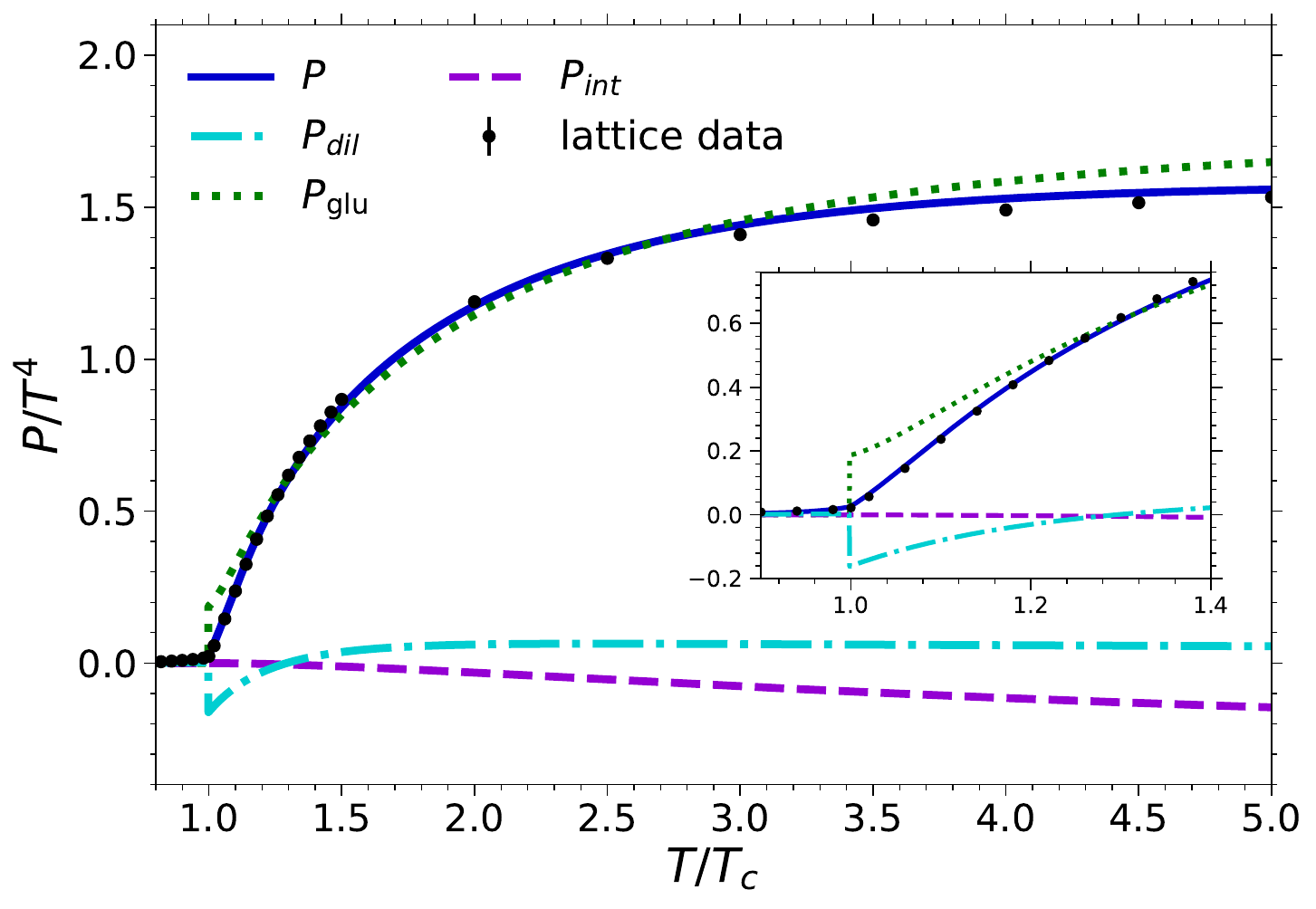}
    \caption{Normalized pressure $P/T^4$ as a function of the reduced temperature $T/T_c$, compared with pure gauge lattice data (black points) \cite{Bors_nyi_2012}. The solid blue curve represents the total pressure $P$. The individual contributions associated with the full dilaton sector $P_{\rm dil}=-\Omega_{\rm dil}$, the quasi-free gluons $P_{\rm glu}$, and the perturbative gluon interactions $P_{\rm int}$ are also shown. The inset provides a closer view of the transition region.}
    \label{fig:pt4}
\end{figure}

Fig. \ref{fig:pt4} shows the normalized pressure $P/T^4$ as a function of the reduced temperature $T/T_c$. The inset displays the same results in a narrower temperature interval around the transition region. The black points correspond to lattice data for pure-gauge $SU(3)_c$ theory \cite{Bors_nyi_2012}. We show the total pressure $P$ and the individual contributions associated with the scalar dilaton field $P_{\rm dil}$, the quasi-free gluons $P_{\rm glu}$, and the perturbative corrections to the gluonic pressure $P_{\rm int}$. Here, $P_{\rm dil}=-\Omega_{\rm dil}$ denotes the full dilaton contribution to the pressure, with $\Omega_{\rm dil}$ defined in Eq.~\eqref{eq:omega_dil} and evaluated at thermal equilibrium. Its negative values near $T_c$ reflect the free-energy cost associated with modifying the gluon condensate relative to its vacuum configuration, whereas $P_{\rm glu}$ provides the positive thermal pressure of quasi-free gluonic modes. Although $P_{\rm dil}$ and $P_{\rm glu}$ are discontinuous at $T_c$, the total pressure remains continuous, as expected for a first-order phase transition.

The model reproduces the lattice data very well over the temperature range considered. Below $T_c$, $P/T^4$  remains small, consistent with the suppression of quasi-free gluonic degrees of freedom in the confined phase. Above the transition, the normalized pressure rapidly increases as the gluon condensate melts and gluonic degrees of freedom are progressively released. 

\begin{figure}[htb]
    \centering
    \includegraphics[width=1\linewidth]{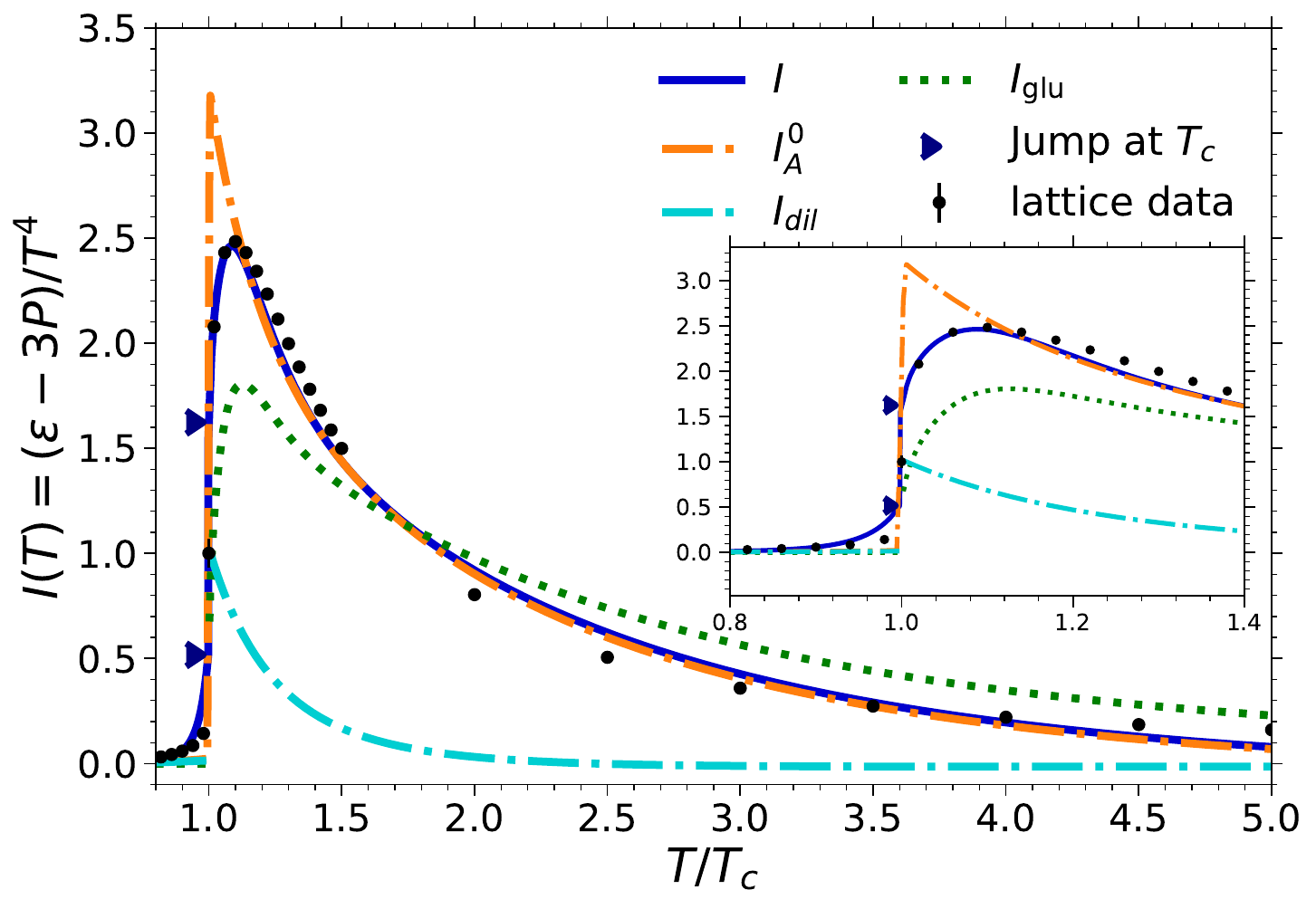}
    \caption{Trace anomaly $I$ as a function of the temperature. The inset provides a closer view of the peak region.  The blue curve $I$ represents the full result, while the orange curve, $I^0_{A}$, shows the result obtained by including the excited glueball states below $T_c$, with their masses fixed at their vacuum values, and using a constant infrared cutoff $K\equiv A$ above $T_c$ (see text for details). $I_{\rm dil}$ and $I_{\rm glu}$ represent the separate contributions of the full dilaton sector and the quasi-free gluons, respectively. The blue triangles mark the endpoints of the jump at $T_c$, whose height equals the normalized latent heat. The black points correspond to the pure-gauge lattice data~\cite{Bors_nyi_2012}.}
    \label{fig:trace_anomaly}
\end{figure}

In Fig.~\ref{fig:trace_anomaly}, we show the trace anomaly $I(T)=(\epsilon-3P)/T^4$ as a function of the reduced temperature $T/T_c$. As follows from Eq.~(\ref{trace}), it is directly related to the temperature derivative of the normalized pressure and is a particularly sensitive probe of the nonperturbative dynamics around the transition. 

In the figure, the blue curve $I$ represents the full result, while the dashed orange curve $I^0_A$ provides a reference calculation to highlight the effects of the temperature-dependent glueball spectrum and the coupling of the gluonic cutoff to dilaton fluctuations. Below $T_c$, this calculation includes the $2^{++}$ and $4^{++}$ excited glueball states with masses fixed at the vacuum values given by Eq.~(\ref{mjvac}), omitting therefore the mass reduction associated with the temperature-dependent string tension $\sigma(T)$ in Eq.~(\ref{mjt}). Their large vacuum masses make their thermal contribution negligible in the confined phase. 
Above $T_c$, the reference calculation uses a constant infrared cutoff $K\equiv A$, instead of the one defined in Eq.~(\ref{cutoffIR}), thereby omitting the fluctuation-dependent modulation of the gluonic cutoff. The resulting trace anomaly remains negligible below $T_c$, develops a pronounced peak just above the transition, and then decreases monotonically. This behavior is qualitatively similar to that reported in Ref.~\cite{DRAGO2004165}.

By contrast, the lattice results show that the trace anomaly continues to increase from $T_c$ up to about $1.15\,T_c$, suggesting that nonperturbative gluonic effects remain significant in this temperature interval. This behavior can be better understood by rewriting the trace anomaly as
\begin{equation}
I(T)=\frac{s}{T^3}-\frac{4P}{T^4},
\label{eq}
\end{equation}
where $s=dP/dT$ is the entropy density. In this region, the growth of $I(T)$ indicates that $s/T^3$ increases faster than $4P/T^4$. Within the present model, this behavior reflects the combined effects of thermal dilaton excitations and the progressive activation of quasi-free gluonic degrees of freedom.

In the full calculation, the temperature-dependent string tension $\sigma(T)$ lowers the excited glueball masses according to Eq.~(\ref{mjt}), making their contribution appreciable as $T_c$ is approached from below. This enhances the pressure in the confinement phase and improves the description of the low-temperature side of the trace anomaly.

The two roles of thermal dilaton fluctuations, discussed in connection with Fig.~\ref{fig:delta_plot}, are illustrated by the separate contributions in Fig.~\ref{fig:trace_anomaly}. The full dilaton sector contribution $I_{\rm dil}$ exhibits a jump at $T_c$ and is subsequently suppressed as the growing fluctuations increase the self-consistently determined effective dilaton mass.

The gluonic contribution $I_{\rm glu}$ instead rises gradually just above $T_c$. This behavior reflects the thermal evolution of the infrared cutoff through the combination $F(T)\langle\Delta^2\rangle$, which regulates the population of quasi-free gluonic modes and modifies their pressure and entropy contributions. Within the adopted cutoff parametrization, the gradual gluonic contribution therefore emerges from the self-consistent thermal fluctuations, while $F(T)$ provides the phenomenological modulation of their influence. As discussed above, this modulation attenuates the fluctuation-dependent contribution to the cutoff at higher temperatures.

A qualitatively similar gradual activation of gluonic degrees of freedom has been considered in a phenomenological description of pure-gauge thermodynamics, where temperature-dependent weights interpolate between glueball and gluon pressures \cite{Kochelev:2016hrx}.

Pure $SU(3)$ gauge theory exhibits a first-order deconfinement transition whose strength is quantified by the dimensionless latent heat. At the transition temperature $T_c$, the confined and deconfined phases have equal pressure, so the thermodynamic identity $\epsilon = Ts - P$ gives
\begin{equation}
\frac{\Delta\epsilon}{T_c^4}
\equiv \frac{\epsilon(T_c^+)-\epsilon(T_c^-)}{T_c^4}
= I(T_c^+) - I(T_c^-)
= \frac{\Delta s}{T_c^3}\, .
\label{eq:latent_heat}
\end{equation}

The enhanced glueball population raises $\epsilon(T_c^-)$, while the fluctuation-dependent cutoff moderates the gluonic contribution just above $T_c$. These effects narrow the energy-density gap and weaken the transition while preserving its first-order character.

The calculation corresponding to the $I^0_{A}$ curve yields $\Delta\epsilon/T_c^4\gtrsim3$, while the full model instead gives
\begin{equation}
\frac{\Delta\varepsilon}{T_c^4}=1.107,
\end{equation}
a reduction of roughly a factor of three. The reduction in latent heat reflects the combined effects of the thermal reduction of the excited glueball masses below $T_c$ and the regulation of the gluonic infrared cutoff by dilaton fluctuations above $T_c$.

This value lies between the central values of two lattice determinations for pure $SU(3)$ gauge theory. Borsányi et al. \cite{PhysRevD.105.074513} report $\Delta\epsilon/T_c^4=1.025(21)_{\rm stat}(27)_{\rm sys}$, while Giusti et al. \cite{Giusti:2025fxu} obtain $\Delta\epsilon/T_c^4=1.175(10)$ by combining estimates from the discontinuities in the entropy density and the trace anomaly at $T_c$.

\section{Conclusions}\label{sec:conclusions}

In this work, we have investigated the finite-temperature equation of state of the pure-gauge $SU(3)_c$ sector within an effective dilaton Lagrangian. The dilaton field encodes the breaking of scale invariance and provides an effective description of the gluon condensate, which dominates the low-temperature phase.

A key ingredient of our approach is the self-consistent treatment of thermal dilaton fluctuations within a Gaussian approximation. The resulting squared effective mass remains nonnegative in the relevant field and temperature range, allowing the thermodynamic potential to remain real without discarding an imaginary contribution. Above $T_c$, the fluctuation variance grows with temperature and feeds back on the effective mass, dynamically suppressing the relative contribution of dilaton excitations without requiring an additional ultraviolet cutoff on the dilaton pressure.

The same fluctuations dynamically regulate the infrared cutoff of quasi-free gluons through $\langle\chi^2\rangle=\bar{\chi}^2+\langle\Delta^2\rangle$. Below $T_c$, the infrared cutoff diverges, suppressing quasi-free gluonic contributions. Above $T_c$, the dilaton mean field $\bar\chi$ vanishes, but the nonzero fluctuation variance keeps the cutoff above its asymptotic value $A$. As $F(T)\langle\Delta^2\rangle$ decreases, the cutoff gradually approaches $A$, allowing progressively lower-momentum gluonic modes to populate the thermal bath. This mechanism regulates the gradual release of quasi-free gluons and produces a smooth rise of their contribution to the trace anomaly above $T_c$. The fluctuation variance is determined self-consistently, while $F(T)$ phenomenologically attenuates its influence on the cutoff at higher temperatures.

We have also included the $2^{++}$ and $4^{++}$ states on the leading even-signature glueball trajectory in the confined phase. Their vacuum masses are used as inputs, while their in-medium evolution is controlled by a temperature-dependent string tension. Its decrease lowers the excited-state masses and enhances their thermal population near the transition, increasing the pressure and entropy of the confined phase.

The combined effect of dilaton fluctuations and excited glueball states improves agreement with lattice thermodynamics: the pressure is well reproduced over the temperature range considered, and the trace anomaly is substantially improved around its peak. Together, the enhanced confined-phase population and the regulated gluonic contribution above $T_c$ significantly reduce the latent heat, bringing the transition strength closer to the lattice result while preserving its first-order character.

These results motivate extending the framework to dynamical quarks, a richer hadronic spectrum and a consistent treatment of chiral dynamics. The additional degrees of freedom, together with fluctuation effects in the gluonic sector, may help account for the thermal crossover observed in lattice simulations of full QCD at physical quark masses and vanishing baryon chemical potential \cite{Aoki_2006}. Such an extension could clarify how gluonic correlations and chiral restoration jointly shape the QCD transition, and how their interplay evolves at finite baryon chemical potential.

\begin{acknowledgments}
It is a pleasure to thank Paolo Parotto for clarifications regarding the lattice data and for helpful discussions.
\end{acknowledgments}
\bibliography{sample}
\end{document}